\documentclass[journal]{./Definitions/vgtc}        

\onlineid{0}

\vgtccategory{Research}

\vgtcpapertype{application/design study}

\title{CircomVis: Visual Debugging of Zero-Knowledge Circuits\\ through Hierarchical Abstraction}

\author{%
    \authororcid{Xuan Chen}{0000-0001-9967-3974},
    \authororcid{Haoyun Guo}{0009-0009-3110-798X},
    \authororcid{Siming Chen}{0000-0002-2690-3588}
}

\authorfooter{
    \item Xuan Chen, Haoyun Guo and Siming Chen are with the School of Data Science, Fudan University, Shanghai, China. Siming Chen is also with the Shanghai Big Data Joint Innovation Lab, Shanghai, China.
    \item Siming Chen is the corresponding author.\\ E-mail: xuanchen24@m.fudan.edu.cn; simingchen@fudan.edu.cn.
}

\abstract{
Circom is a domain-specific language widely used to implement arithmetic circuits for zero-knowledge succinct non-interactive arguments of knowledge (zk-SNARKs). Debugging these circuits is challenging because developers must relate deeply nested source computations to large compiled constraint systems and determine whether they enforce the intended behavior. We present \textit{CircomVis}, a visual analytics system for Circom developers and auditors to review circuit logic template by template. The system coordinates a Template Tree, a Source Semantics Graph, and a Constraint Enforcement view. Abstract partial compilation replaces the internals of confirmed child components with interface-preserving mocks and recompiles the selected scope, exposing local computations and component connections. Users select a component, trace signal relationships across the linked views, and compare source computations and compiled constraints with their intended behavior to locate potential logical errors. We evaluate \textit{CircomVis} through two case studies of previously audited vulnerabilities, a comparative study with six practitioners experienced in zero-knowledge circuit development or auditing, and a 40-case benchmark of bug localization with large language models (LLMs). Experts reported that the hierarchy helped them see relationships they otherwise reconstructed mentally and that partial debugging helped them focus on relevant code. \textit{CircomVis} context improved \texttt{Hit@1} for all three evaluated models, while effects on \texttt{Coverage@3} varied by model. The case studies highlight that reviewing a child component also requires checking how its parent uses it, and linked source and constraint views provide complementary evidence for diagnosis.
}


\teaser{
	\centering
	\includegraphics[width=\linewidth, alt={Teaser}]{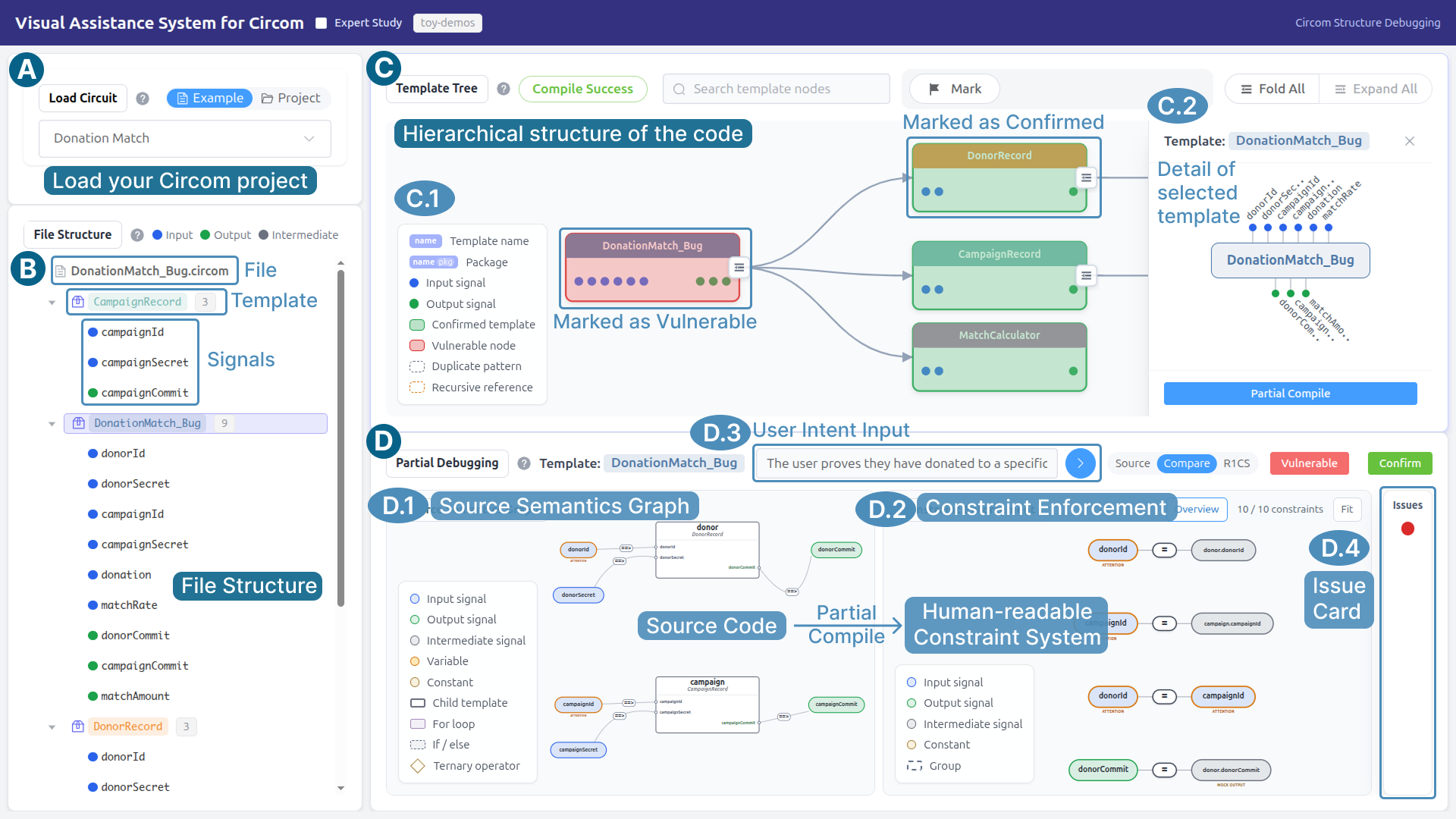}
	\caption{%
		\textit{CircomVis} supports progressive, template-level debugging of Circom circuits.
		(\textbf{A}) The user loads a Circom project.
		(\textbf{B}) \textbf{File Structure} organizes files, templates, and signals.
		(\textbf{C}) The \textbf{Template Tree} shows component composition and inspection status; selecting a template reveals its interface and enables partial compilation.
		(\textbf{D}) \textbf{Partial Debugging} coordinates the (\textbf{D.1}) \emph{Source Semantics Graph} and (\textbf{D.2}) \emph{Constraint Enforcement} view.
		Users describe expected behavior in (\textbf{D.3}); (\textbf{D.4}) presents evidence-grounded issue cards for inspection before users mark the template as vulnerable or confirmed.
	}
	\label{fig:teaser}
}

\graphicspath{{figs/}{Figures/}} 

\usepackage{tabu}                      
\usepackage{booktabs}                  
\usepackage{tabularx}
\usepackage{listings}
\usepackage{lipsum}                    
\usepackage{mwe}                       
\usepackage{amsmath}
\usepackage{amssymb}
\usepackage{algorithm}
\usepackage{algpseudocode}
\usepackage{array}

\usepackage{mathptmx}                  
\usepackage{tikz}                        

\newcommand{\sectionref}[1]{Section\ \ref{#1}}
\newcommand{\figref}[1]{Fig. \ref{#1}}
\newcommand{\figureref}[1]{Figure \ref{#1}}

\begin{document}


\firstsection{Introduction}
\maketitle

Zero-knowledge (ZK) protocols let one party prove a statement without revealing the private information behind it~\cite{goldwasser1989knowledge,goldreich1991proofs,goldreich1994definitions}. The most widely deployed family, zk-SNARKs, represents the statement as an \emph{arithmetic circuit} and compiles it into a constraint system that a proof must satisfy. Such circuits now secure privacy-preserving authentication~\cite{lavin2024survey}, digital identity~\cite{gupta2025zero,ernstberger2024you}, verifiable computation~\cite{sun2024zkllm}, blockchain systems~\cite{sun2021survey}, and emerging financial and security applications~\cite{eshan2025power}. Because the proof certifies exactly what the constraints enforce, a single mis-specified constraint can let a prover satisfy a check that was meant to reject it.

\textit{Circom} is a widely used domain-specific language (DSL) for constructing such arithmetic circuits \cite{belles2022circom}.
Unlike conventional programming languages (e.g., Python), which specify how to compute output signals from input signals, Circom specifies the constraints (i.e., conditions that signal values must satisfy) that define which combinations of signals are valid.
For example, a Python statement may calculate \(y=x^2\).
In a Circom circuit, the central requirement is to enforce that the values assigned to \(x\) and \(y\) satisfy \(y=x^2\).
The correctness of a Circom program therefore depends not only on the values it computes, but also on whether its constraints correctly capture the developer's intended behavior. 
Debugging such a program is fundamentally different from debugging conventional programs. Developers need to understand both how the values are calculated and whether the enforced constraints accurately reflect the intended behavior.

The Circom compiler and existing analysis tools can detect language violations~\cite{belles2022circom}, known defect patterns~\cite{circomspect,wen2024practical}, and constraint-related issues~\cite{jiang2025scalecirc}. Yet a circuit can be fully constrained while enforcing a relation that differs from the developer's intended computation~\cite{chaliasos2024sok}. An incorrect operator or signal connection can affect both computation and constraints consistently. Recognizing the error then requires an understanding of the intended behavior, which may not be explicitly documented. \textbf{The gap between implicit developer intent and the behavior enforced by circuit constraints makes logical errors difficult to recognize.}

A Circom program simultaneously specifies both computation and constraint generation. A statement can compute a value without constraining the corresponding relationship~\cite{wen2024practical}. Although experts can understand these distinctions from source code, they must mentally connect assignments, constraints, and component interfaces across nested templates. \textbf{These relationships are scattered across the code, making it difficult to understand what the circuit enforces as a whole.}

Real-world projects such as ZK Email~\cite{zkemail_verify} and ZK Social Login~\cite{zksync_social_login_circuit} can contain millions of constraints. At this scale, inspecting the complete flattened constraint system is impractical. Constraints generated by child components can dominate a component's compiled constraint system, obscuring its local connections and computations. Yet understanding this local logic still requires knowing how the child components are used and what assumptions they depend on. \textbf{Isolating a component's local behavior is difficult because it is buried in child-component detail but depends on the surrounding interfaces and assumptions.}

To address these challenges, we present \textit{CircomVis}, a visual analytics system informed by formative discussions with four specialists in cryptography and ZK systems and an analysis of reported circuit vulnerabilities. The system makes circuit relationships visible, helping developers examine whether the implemented logic matches their intended behavior.

\textit{CircomVis} also links the template hierarchy, source code, and constraint views so that developers can follow circuit relationships across representations. Selecting a signal or relation highlights the corresponding source statements and constraints within its component context. This coordination brings scattered evidence together, reducing the need to mentally reconstruct connections while navigating the code.

To make local behavior easier to inspect, \textit{CircomVis} introduces \emph{abstract partial compilation}. For a selected template, it replaces the computations of confirmed child components with interface-preserving mocks and generates a reduced constraint system. This exposes the template's own logic and its connections to child components. Developers can review child templates and then examine how their parent uses them, building an understanding of the circuit step by step.

We evaluate \textit{CircomVis} through two case studies of previously audited vulnerabilities and a comparative study with six domain experts. The case studies show how visual inspection connects unsafe signal relationships to their source-level causes. Experts reported that the template tree supported structural understanding and that partial debugging helped them focus on relevant code. In this small study, descriptive comparisons showed higher mean diagnosis scores with \textit{CircomVis}. A benchmark of localization with large language models (LLMs) showed that \textit{CircomVis} context increased \texttt{Hit@1} for all three evaluated models, while \texttt{Coverage@3} increased for two models and decreased by 11.2 percentage points for \textit{GPT-5.6-terra}.

The contributions of this work are:

\begin{itemize}
\item We introduce a set of structure-preserving abstraction and aggregation techniques, including \emph{abstract partial compilation}, that turn large constraint systems into manageable local views for progressive inspection.

\item We present \textit{CircomVis}, a visual analytics system that coordinates hierarchical navigation, source semantics, and constraint views, enabling developers to compare implemented logic with their expectations and locate potential logical bugs.

\item We contribute design lessons for visual debugging of hierarchical ZK circuits, grounded in two real-world vulnerability cases and a study with six ZK practitioners. These lessons emphasize reviewing component assumptions at their use sites and matching the scope of local inspection to the diagnostic question.
\end{itemize}


\section{Background}
\label{sec:2}

This section introduces arithmetic circuits and a model of Circom programs that distinguishes component hierarchy, source-level dependencies, and compiled constraint relations.

\subsection{Arithmetic Circuits and Constraints}
\label{sec2:bg-r1cs}

In a zk-SNARK, the statement to be verified is encoded as an \emph{arithmetic circuit}, a set of equations that the values of a computation must satisfy.
These equations are commonly represented as a \emph{Rank-1 Constraint System} (R1CS) of the following form:

\begin{equation}
A_i(\mathbf{s})B_i(\mathbf{s})=C_i(\mathbf{s}),
\quad i=1,\ldots,m.
\label{eq:r1cs}
\end{equation}

Here, \(m\) is the number of constraints, and \(\mathbf{s}=(s_0,s_1,\ldots,s_n)\) contains \(n\) circuit signals and a fixed coordinate \(s_0=1\). Each \(A_i\), \(B_i\), and \(C_i\) is a linear combination of these coordinates over the prime field \(\mathbb{F}_p\). The fixed coordinate represents constant terms. All arithmetic is performed modulo \(p\).
Each equation is called a \emph{constraint}, and the name \emph{rank-1} reflects that each constraint involves at most one multiplication of two linear combinations.
More complex operations, such as comparisons or hash functions, must be expressed through many such low-level relationships.
An assignment of signal values $\{s_1, s_2, \dots, s_n\}$ is called a \emph{witness}. A witness is accepted only when it satisfies every constraint in the circuit.

Circuit correctness therefore concerns the complete set of witnesses that the constraints accept.
An \emph{under-constrained} circuit accepts some witnesses that violate the developer's intention because a necessary relationship is missing or too weak.
An \emph{over-constrained} circuit rejects some intended witnesses because its relationships are too restrictive or contradictory.
Tests producing intended witnesses do not establish whether unintended witnesses would also be accepted.

\subsection{Circom Programming and Circuit Representation}
\label{sec2:bg-circom}
\label{sec2:bg-model}

\begin{figure}[t]
    \centering
    \includegraphics[width=\linewidth]{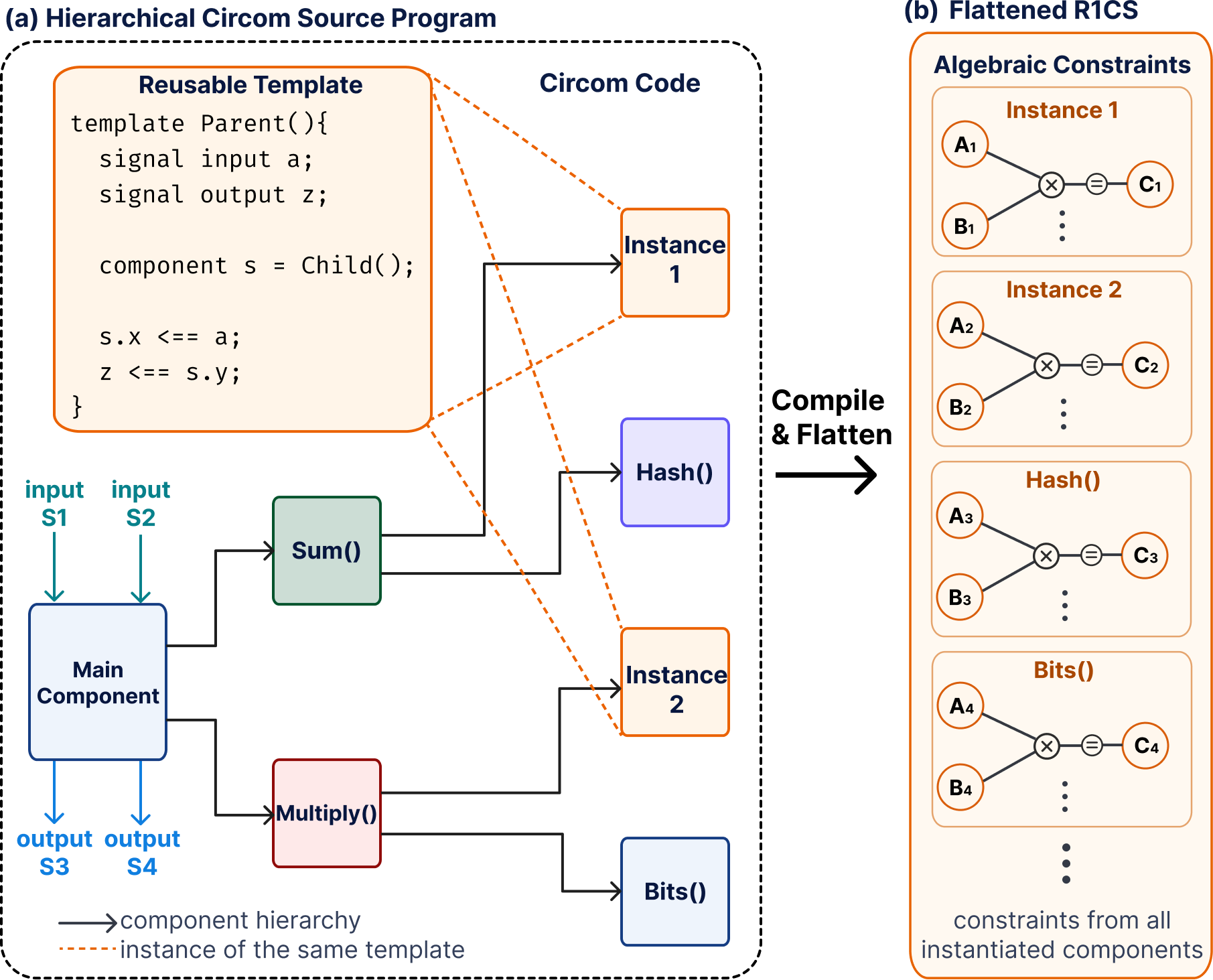}
    \caption{(a) Reusable templates are instantiated as components. Black arrows denote component nesting, and orange dashed links indicate instances of the same template. (b) Compilation produces flattened R1CS equations, grouped here by their source components for illustration.}
    \label{fig:circom-hierarchical-structure}
\end{figure}

\emph{Circom} is a DSL for describing arithmetic circuits and compiling them into R1CS \cite{belles2022circom}. Developers define reusable modules, called \emph{templates}, which can be instantiated multiple times as \emph{components} during compilation \cite{belles2022circom}.
A template declares \emph{signals}, which represent the input, output, and intermediate values of the circuit, and may contain arithmetic expressions and nested component instances.
For a Circom program \(P\) with a designated main component, fixed template parameters, and a fixed compilation configuration, we model its structure and relations as
\begin{equation}
\mathcal{M}(P)=(H,G,\mathcal{R}).
\label{eq:circuit-model}
\end{equation}
In the rooted tree \(H=(U,E_H)\), each node represents a component instance, and \((u,v)\in E_H\) means that \(u\) directly contains \(v\).
Each instance retains its template, parameter values, and instance path. Instances of the same template occupy distinct positions in \(H\) (\figref{fig:circom-hierarchical-structure}(a)).

The directed graph \(G=(V,E_G)\) describes source-level dependencies. Its nodes represent signals, constants, and source operations; edges connect operands to operations and operations to assigned signals. These signal dependencies are distinct from the component-nesting edges in \(H\). Source elements retain their component context and source locations, with array indices and enclosing control structures recorded where applicable.

Compilation produces \emph{witness-generation code} for computing signal values and R1CS constraints specifying enforced relations. For example, \verb|y <-- x * x| and \verb|y <== x * x| compute the same witness value for \texttt{y}, but only \verb|<==| introduces the constraint \(y=x^2\). The graph \(G\) retains these operator types to distinguish their source-level roles.

The set \(\mathcal{R}=\{r_1,\ldots,r_m\}\) contains the compiled R1CS equations defined in Eq.~\ref{eq:r1cs}, as illustrated in \figref{fig:circom-hierarchical-structure}(b). Compilation flattens the component hierarchy into these equations, so component nesting is no longer explicit in \(\mathcal{R}\). Unlike directed source dependencies, the equations express algebraic relations among signals. Qualified signal names and compiler symbol mappings relate source signals to their compiled counterparts; this correspondence need not be one-to-one after simplification.

A dependency in \(G\) does not by itself establish that the corresponding relation is enforced by \(\mathcal{R}\), and a witness-only assignment may be constrained elsewhere. Together, \(H\), \(G\), and \(\mathcal{R}\) distinguish where a component occurs, how its values are computed or connected, and which relations are enforced.

\section{Related Work}
\label{sec:3}

We review research on ZK circuit analysis, visual debugging across representations, and hierarchical abstraction.

\subsection{Analysis and Verification of ZK Circuits}
\label{sec:rw-zk-analysis}

The Circom compiler reports syntax and type errors~\cite{belles2022circom}. Circomspect checks for issues such as unsafe assignments and potentially unconstrained signals~\cite{circomspect}, while ZKAP detects semantic vulnerability patterns through circuit-dependence-graph queries~\cite{wen2024practical}.

Picus and ConsCS analyze whether the checked signals are uniquely determined by their inputs~\cite{pailoor2023automated,jiang2025conscs}. CIVER uses component hierarchy for modular verification of weak safety, tag specifications, and supplied pre- and postconditions~\cite{civer}. ScaleCirc reduces redundant analysis through circuit deduplication and constrainedness propagation~\cite{jiang2025scalecirc}. Coda supports functional verification through refinement types and Coq proof obligations for circuits expressed in its language~\cite{liu2024certifying}.

zkFuzz uses mutation-based fuzzing to expose inconsistencies between execution traces and constraints~\cite{takahashi2026zkfuzz}, while MTZK tests ZK compilers through metamorphic relations~\cite{xiao2025mtzk}. The R1CS Circuit Visualiser displays the signal hierarchy of a compiled circuit~\cite{lamperd2020r1csvisualiser}.

\begin{table}[t]
\centering
\caption{Capabilities of representative ZK circuit tools.}
\label{tab:zk-tool-comparison}
\footnotesize
\setlength{\tabcolsep}{1.2pt}
\newcommand{\zkcaphead}[1]{{\fontsize{7}{8}\selectfont\bfseries\shortstack{#1}}}
\begin{tabular*}{\columnwidth}{@{\extracolsep{\fill}}lcccccc@{}}
\toprule
\zkcaphead{Tool} &
\zkcaphead{Static\\checks} &
\zkcaphead{Formal\\verification} &
\zkcaphead{Automated\\testing} &
\zkcaphead{Hierarchy\\browsing} &
\zkcaphead{Source--\\constraint\\links} &
\zkcaphead{Intent-\\guided\\review} \\
\midrule
Circom~\cite{belles2022circom}
  & $\checkmark$ & --- & --- & --- & --- & --- \\
Circomspect~\cite{circomspect}
  & $\checkmark$ & --- & --- & --- & --- & --- \\
ZKAP~\cite{wen2024practical}
  & $\checkmark$ & --- & --- & --- & --- & --- \\
\shortstack[l]{Picus~\cite{pailoor2023automated},\\ConsCS~\cite{jiang2025conscs}}
  & --- & $\checkmark$ & --- & --- & --- & --- \\
CIVER~\cite{civer}
  & --- & $\checkmark$ & --- & --- & --- & --- \\
Coda~\cite{liu2024certifying}
  & --- & $\checkmark$ & --- & --- & --- & --- \\
zkFuzz~\cite{takahashi2026zkfuzz}
  & --- & --- & $\checkmark$ & --- & --- & --- \\
MTZK~\cite{xiao2025mtzk}
  & --- & --- & $\checkmark$ & --- & --- & --- \\
\shortstack[l]{R1CS\\Visualiser~\cite{lamperd2020r1csvisualiser}}
  & --- & --- & --- & $\checkmark$ & --- & --- \\
\midrule
\textbf{\textit{CircomVis}}
  & --- & --- & --- & $\checkmark$ & $\checkmark$ & $\checkmark$ \\
\bottomrule
\end{tabular*}
\end{table}

\textit{CircomVis} complements these analyses through intent-guided visual inspection of source computations and compiled constraints (Table~\ref{tab:zk-tool-comparison}).

\subsection{Visual Debugging Across Program Representations}
\label{sec:rw-cross-representation}

Visual analytics combines automated analysis with interactive views to support human reasoning~\cite{keim2008visualanalytics,sacha2014knowledge,adamakis2025humancentered}. Work on visual insight mining studies how visual representations connect data to insights, while problem-driven design patterns connect domain requirements to analytical and visual solutions~\cite{lian2025insight,wu2025requirement}. In data-intensive programming, Chen et al. identify aligning evidence across artifacts and checking observations against expectations as recurring debugging needs~\cite{chen2026evidence}.

Software visualization supports the inspection of program structure and behavior~\cite{diehl2007software}. Beck and Diehl compare architectural decompositions and code dependencies, while Helveg and CodeSkyline support navigation from codebase structure to source details~\cite{beck2013architectures,stepanek2025helveg,reynolds2026codeskyline}. For a specific debugging question, program slicing and dependence graphs identify statements that may affect a selected value~\cite{weiser1984program,horwitz1990interprocedural}, and coordinated views let users follow related evidence across representations~\cite{roberts2007coordinated}. CrossCode supports navigation across levels of execution detail~\cite{hayatpur2023crosscode}. CodeLin places transformation semantics and data lineage alongside scripts, HYPNOS traces individual results through intermediate data, and DaV\textsuperscript{3}is lets analysts follow automatically detected data flows through source code during vulnerability review~\cite{cai2025codelin,cai2025hypnos,mertz2026dav3is}.

DisViz links source code to disassembled instructions, and ChiselTrace combines source-level signal dependencies with simulation evidence~\cite{hye2026disviz,brand2025chiseltrace}. Draco's interface lets users inspect logical rules and trace their role in visualization recommendations~\cite{schmidt2024draco}. LEVA uses LLMs to recommend insights based on the user's task and selection~\cite{zhao2024leva}, while ChatDBG grounds LLM explanations in debugger state~\cite{levin2024chatdbg}.

\subsection{Hierarchical Abstraction and Scalable Visual Analysis}
\label{sec:rw-hierarchical-analysis}

Hierarchical aggregation and multiscale visualization organize large structures into levels of detail~\cite{elmqvist2010hierarchical,solen2026multiscale}. Aichem et al. show that the effects of aggregating or hiding network groups depend on the task~\cite{aichem2025aggregate}. Graphon-based abstraction summarizes large multilayer networks, and HiRegEx allows users to narrow a hierarchical analysis to nodes, paths, or subtrees~\cite{wu2025graphon,li2025hiregex}. TopicBubbler supports exploration across levels of a topic hierarchy~\cite{feng2023topicbubbler}, while DFCollection links collection overviews to individual data facts~\cite{li2026dfcollection}. VisHSEMM combines automatic extraction of document hierarchies with interactive review and refinement~\cite{liu2026vishsemm}. CIVER uses component hierarchy for bottom-up verification, while ScaleCirc reuses analysis results across repeated circuit structures~\cite{civer,jiang2025scalecirc}. Our focus is intent-guided visual comparison of source computations and compiled constraint enforcement. CircomVis links witness computation with constraint enforcement, helping users examine whether relationships computed by witness-only assignments are enforced by constraints elsewhere in the circuit.

\section{Design Rationale and Requirements}
\label{sec:4}

We combined analysis of reported ZK vulnerabilities with formative discussions to organize seven bug families and identify design requirements for \textit{CircomVis}. The bug families connect known root causes to their visual manifestations in template-level inspection and guide the system’s design.

\subsection{Formative Discussions and Bug Analysis}
\label{sec:system-corpus}

We collaborated with four specialists for more than a year to discuss circuit-debugging challenges and system design. They included two PhD students in cryptography and two professors specializing in ZK systems. None of them participated in the expert study (\sectionref{sec:expert-study}).

The experts described manually drawing project structure diagrams and reviewing circuits template by template, motivating explicit hierarchy navigation and local inspection. We also examined recurring questions in Circom community discussions on Telegram and Discord. The experts identified small source-level mistakes as a common and difficult-to-locate source of debugging problems, reinforcing the need to trace individual relationships within their component context.

We examined reported bugs in the 0xPARC ZK Bug Tracker~\cite{0xparc_zk_bug_tracker} and zkBugs~\cite{zksecurity_zkbugs}, alongside prior studies of ZK circuit vulnerabilities. Wen et~al.
identify three main classes of Circom vulnerabilities: nondeterministic signals, unsafe component usage, and constraint-computation discrepancies~\cite{wen2024practical}. Chaliasos et~al.
discuss root causes including assigned-but-unconstrained variables, missing input constraints, and unsafe circuit reuse~\cite{chaliasos2024sok}.
Through discussions with the experts, we synthesized these findings into the seven bug families in Table~\ref{tab:visual-bug-taxonomy}. These families connect established root causes to template-level inspection tasks. In real-world cases, a root cause can produce several visual manifestations, and a family can involve multiple root causes. The supplementary material illustrates how these bugs manifest in \textit{CircomVis}.

\begin{table}[t]
\centering
\caption{Seven bug families guiding the design of \textit{CircomVis}.}
\label{tab:visual-bug-taxonomy}
\small
\setlength{\tabcolsep}{3pt}
\renewcommand{\arraystretch}{1.08}
\begin{tabularx}{\linewidth}{@{}>{\raggedright\arraybackslash}p{0.39\linewidth} >{\raggedright\arraybackslash}X@{}}
\toprule
\textbf{\textit{CircomVis} bug family} & \textbf{Grounding in prior work} \\
\midrule
Missing constraint / witness-only computation &
Assigned-but-unconstrained variables; nondeterministic signals; constraint--computation discrepancies~\cite{wen2024practical,chaliasos2024sok}. \\
\midrule
Unsafe component boundary usage &
Unsafe component usage; missing constraints on component inputs or outputs; unsafe circuit reuse~\cite{wen2024practical,chaliasos2024sok}. \\
\midrule
Wrong local arithmetic relation &
Incorrect translation of logic into constraints; functional correctness errors~\cite{chaliasos2024sok,wen2024practical}. \\
\midrule
Wrong dependency / wrong wiring &
Incorrect use of component signals; programming errors involving signal or index selection~\cite{wen2024practical,chaliasos2024sok}. \\
\midrule
Integer / range / field semantic mismatch &
Arithmetic field errors; missing range or bit-width preconditions at component boundaries~\cite{chaliasos2024sok}. \\
\midrule
Overconstraint / extra unintended relation &
Over-constrained circuits; constraints that reject values admitted by the intended computation~\cite{chaliasos2024sok,wen2024practical}. \\
\midrule
Index / branch / selector logic error &
Incorrect indexing; logical errors; incorrect translation of conditional logic into constraints~\cite{chaliasos2024sok}. \\
\bottomrule
\end{tabularx}
\end{table}

These findings informed an early prototype (documented in the supplementary material) whose debugging panel emphasized compiled constraints and formal verification results. Expert feedback highlighted the need to connect these results to source-level behavior and help developers explore how the circuit implements their intended computation. This motivated a workflow centered on scope selection, signal tracing, and interpretation of linked source and constraint evidence.

\subsection{Design Requirements}
\label{sec:system-design-requirements}

\textit{CircomVis} supports Circom developers and auditors in checking whether circuits enforce their intended behavior. Users select a component in its usage context and inspect relevant signal relationships, source logic, and constraints, using their application knowledge to interpret the evidence and guide further inspection. We identify six design requirements:

\textbf{DR1: Make the review scope explicit.}
Developers should be able to navigate the component hierarchy and clearly identify which component instance is currently being reviewed. 
This requirement is informed by specialists' accounts of manually drawing project structures and reviewing circuits template by template.

\textbf{DR2: Reduce global complexity to local logic.}
Building on the specialists' template-by-template review practice, the system should expose the selected component's local logic while abstracting reviewed child internals.

\textbf{DR3: Support intent--implementation comparison.}
Developers should be able to compare what a component is expected to do with the relationships actually implemented in the circuit. Feedback on the early prototype emphasized connecting constraint-level results to source-level behavior and the intended computation.

\textbf{DR4: Distinguish computation from enforced constraints.}
The system should make clear whether a relationship is only used to compute a value or is actually enforced by the compiled constraints. Because Circom separates witness computation from constraint generation, a source-level dependency alone does not establish constraint enforcement (\sectionref{sec2:bg-circom}).

\textbf{DR5: Preserve assumptions across component boundaries.}
When child components are abstracted, the assumptions governing their use should remain visible and traceable. Reported unsafe component usage and missing input constraints motivate retaining the assumptions under which child components are used~\cite{wen2024practical,chaliasos2024sok}.

\textbf{DR6: Support reasoning about common logic errors.}
Guided by the bug families in Table~\ref{tab:visual-bug-taxonomy}, the system should support inspection of dependencies, wiring, ranges, indices, and conditional behavior beyond missing constraints.


\section{System Architecture and Interaction}
\label{sec:5}

\begin{figure*}[t]
\centering
\includegraphics[width=\textwidth]{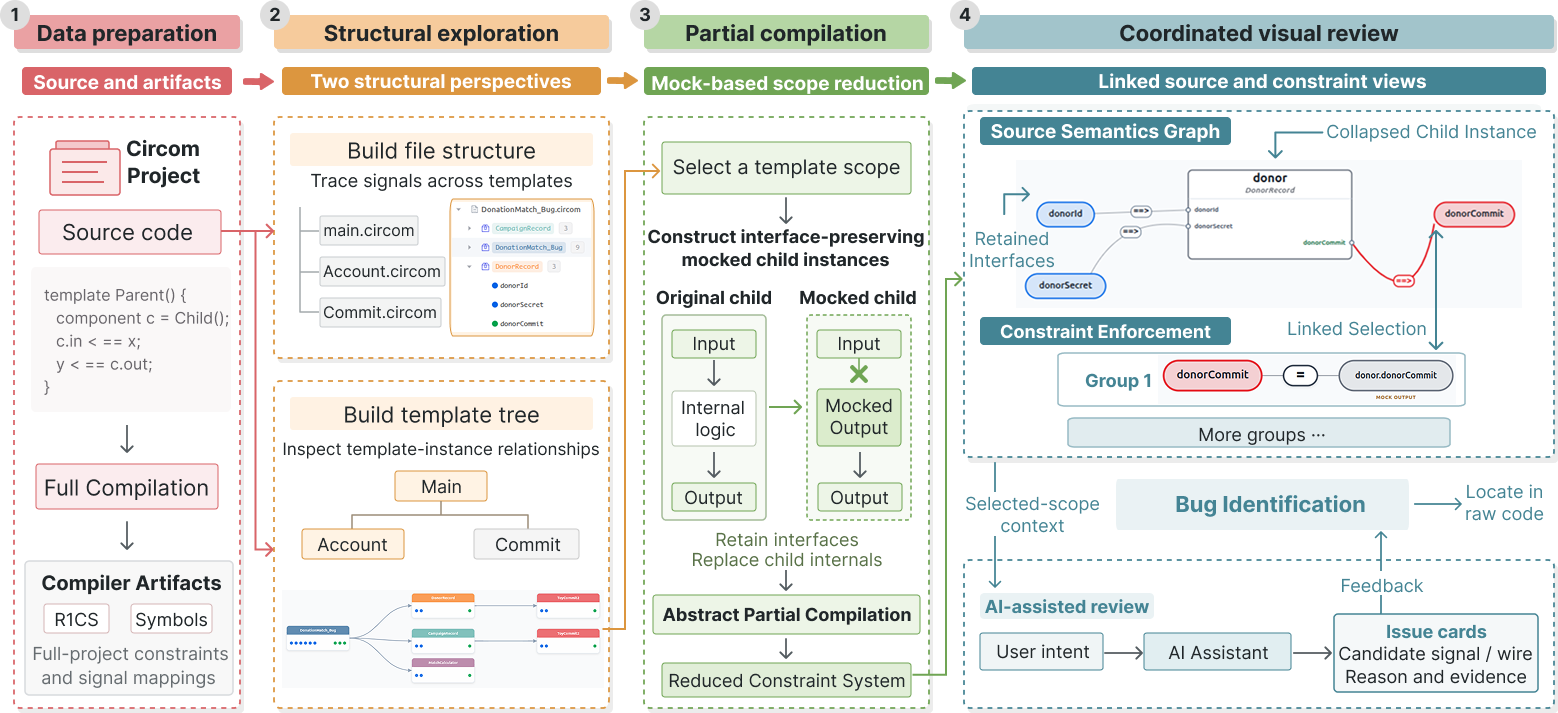}
\caption{\textit{CircomVis} workflow.
(1) Prepare source code and full-compilation artifacts.
(2) Browse files, templates, and signals in File Structure and inspect instance relationships in the Template Tree.
(3) Select a template scope; abstract partial compilation replaces \emph{confirmed} child computations with interface-preserving mocks, producing reduced constraints.
(4) Group, compress, and aggregate local computations and enforced relations in coordinated source and constraint views.
Linked selection supports comparison with user expectations and tracing to relevant source statements.
An optional AI assistant uses selected-scope context and user intent to suggest issue cards for inspection.}
\label{fig:workflow}
\end{figure*}

\figureref{fig:teaser} shows the interface, and \figref{fig:workflow} summarizes the workflow. The system takes a Circom project as input (\figref{fig:teaser}(A)). Static analysis of its source files supports structural exploration independently of full compilation, which produces R1CS constraints and symbol mappings for inspecting enforced relations.

The \emph{File Structure} view (\figref{fig:teaser}(B)) organizes source files, their template definitions, and the signals declared within each template. Users can browse this hierarchy and open the corresponding source code. Signal colors distinguish inputs, outputs, and intermediate signals. Alongside this source-based organization, the \emph{Template Tree} (\figref{fig:teaser}(C)) shows component nesting and interfaces, helping users identify a scope for inspection.

For the selected scope, we introduce \emph{abstract partial compilation}, an algorithm designed to support local visual inspection. It replaces the internal computations of confirmed child components with interface-preserving mocks and recompiles the transformed program to produce a reduced constraint system. The \emph{Partial Debugging} workspace (\figref{fig:teaser}(D)) links the \emph{Source Semantics Graph} and \emph{Constraint Enforcement} view. Users can examine how values are computed and which relationships are enforced within this local scope, trace relevant signal connections, and judge whether the implemented relationships match their intended behavior.

\subsection{Template Tree and Scope Selection}
\label{sec:template-tree}

The \emph{Template Tree} (\figref{fig:teaser}(C.1)) makes a component's usage context and review scope explicit (DR1). Nodes represent source-level component instances or aggregated groups, labelled by their template definitions; links show component nesting. Consistent template colors identify repeated uses, while template details (\figref{fig:teaser}(C.2)) retain instance paths and source context.

The tree is constructed through static source analysis independently of full project compilation, so users can browse the structure while compilation continues in the background. If compilation fails, the templates identified in compiler diagnostics are highlighted in the tree, guiding users to the relevant source context (DR1).

To reduce visible complexity, sibling calls to the same template share a displayed node while retaining their member instance names. Array and loop-generated declarations are summarized without enumerating every compiled instance, and recursive template references terminate at reference nodes. Folding, expansion, and node bookmarks let users hide confirmed branches, restore their details, and return to locations marked for further inspection (DR2). Each node displays its input and output signals. Selecting a signal highlights related signals in neighboring components, allowing users to follow source-level computational relationships across interfaces (DR5, DR6).

Users select a node and choose \emph{Partial Compile}. For parameterized templates, they reuse available project parameter candidates or enter concrete values. These compile-time parameters determine the instantiated circuit and must be specified for local compilation. Users may begin with a smaller valid configuration, then recompile using the target project's parameter values.

\subsection{Abstract Partial Compilation}
\label{sec:abstract-partial-compilation}
\begin{figure}[t]
\centering
\includegraphics[width=0.9\linewidth]{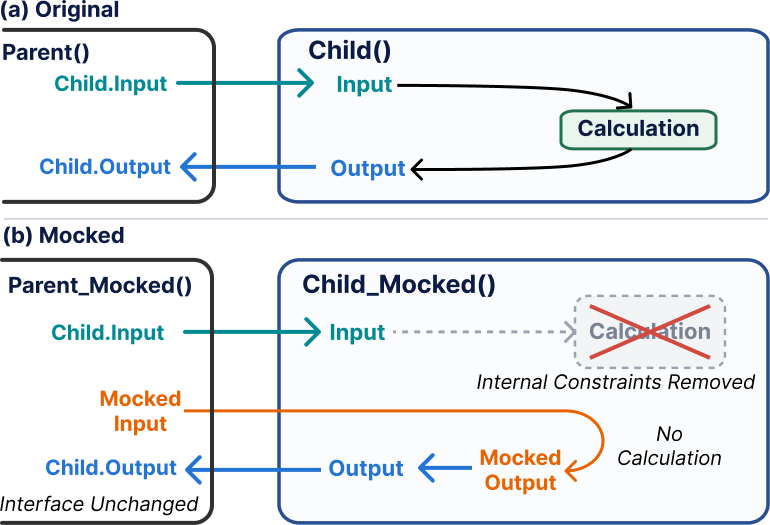}
\caption{Mocking a confirmed child for partial compilation.
(a) Original input-to-output computation.
(b) The mock removes internal computation and constraints, preserving the parent's input and output connections.
A fresh auxiliary input supplies the mock output via an equality constraint.}
\label{fig:mocked-template}
\end{figure}

Compiling a selected template normally includes all its descendants and can produce a large constraint system. Abstract partial compilation reduces this complexity by replacing confirmed children with interface-preserving mocks, exposing the parent's local logic and use of child interfaces (DR2, DR5). The mocks retain input and output ports and the parent's connections to them. Fresh auxiliary inputs supply mock outputs through equality constraints, replacing the child's internal computation and constraints. Unconfirmed children retain their original implementations. \figureref{fig:mocked-template} illustrates the transformation. Let $T_C(P)$ replace the selected confirmed children $C$ in scope $P$ with these mocks. It removes their interiors from $H$ and $G$, retaining parent logic and interface connections. Recompilation yields $\mathcal{R}_C=\operatorname{Compile}_{\mathrm{R1CS}}(T_C(P))$ under the selected parameters and configuration.

Abstract partial compilation assumes that users have reviewed the abstracted children, and it focuses on the parent's local logic and use of their interfaces. Relations enforced inside mocked children are omitted. Successful partial compilation establishes compilability of the transformed program under the selected parameters, while full compilation checks the original project in the background.

\subsection{Local Visual Representations}
\label{sec:views}

\begin{figure}[t]
\centering
\includegraphics[width=0.8\linewidth]{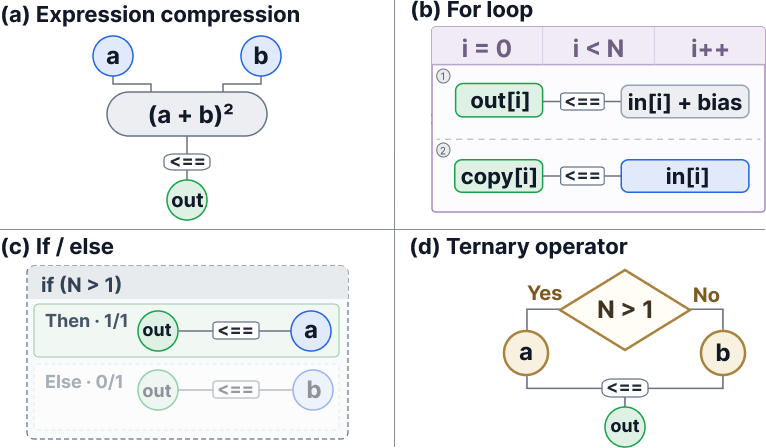}
\caption{Source Semantics Graph encodings.
(a) Expression compression preserves signal connections around compact computation nodes.
(b) A \texttt{for} loop groups indexed assignments under a three-part header.
(c) \texttt{if/else} separates branches and fades inactive content.
(d) Ternary expressions link a condition diamond to two values via Yes/No edges.}
\label{fig:source-control-structures}
\end{figure}

After partial compilation, the two local views present source computations and connections alongside compiled constraint relations. In the \emph{Source Semantics Graph}, child components appear as boxes with visible interface ports and hidden internals. Complex computations are aggregated into intermediate nodes while retaining the signal connections on either side of \texttt{<==} and \verb|<--| (\figref{fig:source-control-structures}a).

Assignment operators remain visible, and dashed edges distinguish witness-only assignments from assignments that also generate constraints (DR4). Users inspect related equations to determine whether a witness-only computation leaves an intended relationship unenforced. Dedicated visual encodings organize \texttt{for} loops, \texttt{if/else} branches, and ternary operators without expanding every computation (\figref{fig:source-control-structures}b--d). Array accesses retain their index expressions, while repeated elements are grouped together (DR6).

The \emph{Constraint Enforcement} view presents the reduced constraint system as readable equations. It replaces signal identifiers with source-level names, simplifies expressions, and displays coefficients in a more readable form while preserving their prime-field meaning. Recurring equation patterns and related array signals are grouped to reduce repetition. Users can begin with an overview of these groups and open a group to inspect individual constraints (DR4, DR6).

\subsection{Linked Exploration and Source Tracing}
\label{sec:linked-exploration}

The \emph{Source Semantics Graph} and \emph{Constraint Enforcement} view provide complementary perspectives on the same inspection scope. Different issues become apparent at different levels. Compiled constraints can expose enforced algebraic relations that are difficult to follow in source code, while the source view preserves compact structures, such as loops, that may expand into many constraints.

Linked selection connects corresponding elements across the two views, helping users trace suspicious relationships and compare how values are computed with how they are constrained (DR3, DR4, DR6). Selecting a signal or expression highlights related elements across the two views, while selecting an operator highlights its input and output connections. Users can follow these relationships while keeping both representations visible, reducing the need to mentally reconstruct their correspondence.

When a relationship appears suspicious, users can trace it back to the source code. Source tracing uses string matching to locate relevant statements for inspection. Double-clicking a signal locates its declaration in \emph{File Structure}, while double-clicking a child component locates its template. Users can then open the corresponding source file and inspect the surrounding statements. This connects local visual inspection with source-code diagnosis while retaining the relevant component context.

\subsection{Review Workflow}
\label{sec:review-workflow}

By inspecting source computations and compiled constraints and comparing them with the intended behavior, users can mark a template as \emph{Confirmed} or \emph{Vulnerable} to record their judgment. Templates imported from installed libraries, such as \texttt{circomlib}, are marked \emph{Confirmed} by default. These labels appear in the Template Tree. Following expert feedback, reviewed branches can be folded to reduce detail. Labels are stored by template name and shared across instances (DR1, DR2).

A \emph{Confirmed} label expresses the user's judgment under the reviewed parameters and input assumptions. Some children rely on input conditions enforced by their callers rather than internally. When reviewing a parent, users therefore check whether its connections and constraints satisfy these conditions, even when the child is marked \emph{Confirmed}. In a bottom-up review, users first inspect a child's behavior and then check how its parent supplies inputs and uses outputs.

Optional LLM assistance uses the selected scope and a description of intended behavior to propose issue cards. Each card links a candidate issue and explanation to relevant graph elements. Users inspect the cited evidence through the same linked views before accepting or dismissing a suggestion (DR3).

\section{Evaluation}
\label{sec:6}

We evaluate \textit{CircomVis} through two real-world vulnerability cases showing how analysts narrow inspection scope and trace unsafe signal connections to source-level causes. A comparative study with six experts examines diagnosis performance, perceived usability, and integration into debugging workflows. An LLM benchmark tests whether system context helps localize documented bugs with supplied intent.

\begin{figure*}[t]
    \centering
    \includegraphics[width=\textwidth]{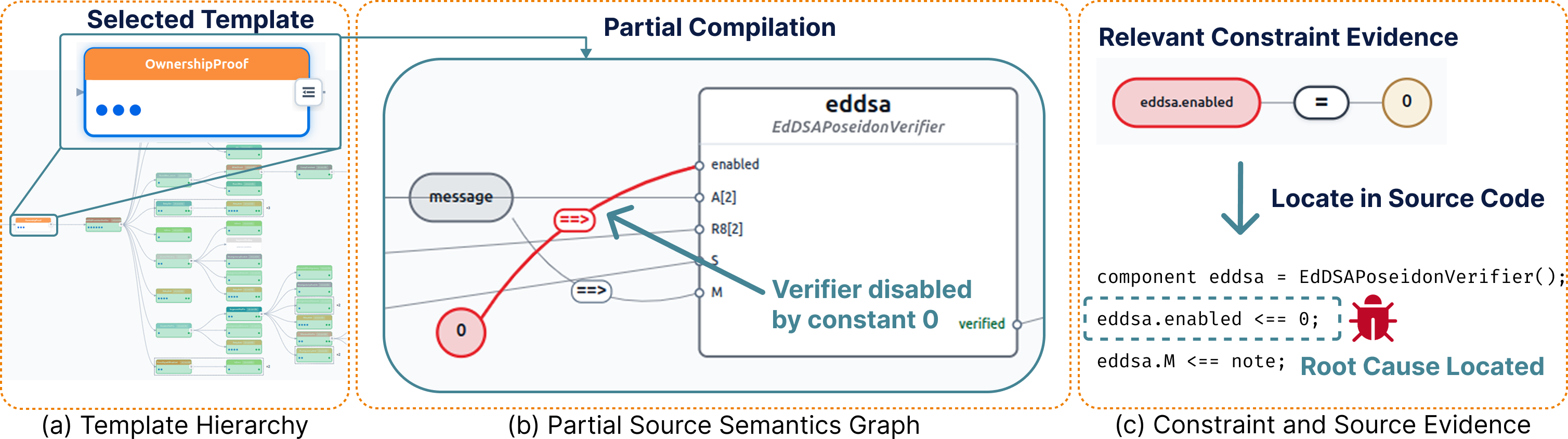}
    \caption{Disabled ownership verification in Zkopru.
    (a) Select \texttt{OwnershipProof} from the complete project hierarchy.
    (b) Partial compilation exposes constant zero connected to \texttt{EdDSAPoseidonVerifier.enabled} in the Source Semantics Graph.
    (c) The corresponding constraint and source provenance locate the assignment disabling signature verification.}
    \label{fig:case1-zkopru}
\end{figure*}

\subsection{Real-World Case Studies}
\label{sec:real-world-case-studies}

We use two previously audited vulnerabilities to demonstrate how analysts move from a project hierarchy to the source-level cause of an unsafe signal connection. The authors conducted both walkthroughs on known vulnerabilities. Both cases were discovered through independent security audits and were subsequently fixed by the project developers. The vulnerabilities are caused by small but security-critical signal connections that are easy to overlook during code inspection.

\subsubsection{Case 1: Disabled Ownership Verification in Zkopru}
\label{sec:case-zkopru}

Zkopru uses ZK proofs to support private asset transfers and exchanges on a blockchain~\cite{zkopru_github}. This case was reported in a security audit by Least Authority \cite{leastauthority2021zkopru}.

\figureref{fig:case1-zkopru} illustrates the analysis workflow. Starting from the project-level template hierarchy, the analyst selects \texttt{OwnershipProof} and applies partial compilation.
This abstracts the internals of confirmed child components while preserving their interfaces and the parent's local signals and constraints. For the inspected configuration, regular compilation produces 21,971 constraints dominated by \textit{EdDSA} verification \cite{circomlib}, whereas abstract partial compilation yields a local artifact with seven constraints. In the Source Semantics Graph, the constant \verb|0| node is connected to the verifier's \texttt{enabled} port (\figref{fig:case1-zkopru}(b)). The Constraint Enforcement view confirms that the compiled system enforces \texttt{eddsa.enabled = 0}. Finally, source tracing locates the assignment to \texttt{eddsa.enabled} in the source code.

Assigning zero to \texttt{enabled} disables the intended signature check, potentially allowing invalid signatures to be accepted. This defect can be overlooked because tests using only valid signatures may still pass. \textit{CircomVis} makes the constant-zero connection visible and links it to the corresponding constraint and source assignment.

\subsubsection{Case 2: Disabled Nullifier Verification in Panther}
\label{sec:case-panther}

Panther is a privacy-oriented protocol whose \texttt{ZSwapV1} circuit supports private asset transactions~\cite{panther_core_github}. A nullifier marks an asset as spent to prevent it from being spent again. Veridise reported a vulnerability in this circuit that could disable the nullifier check~\cite{veridise_panther_audit}.

\begin{figure*}[t]
    \centering
    \includegraphics[width=\textwidth]{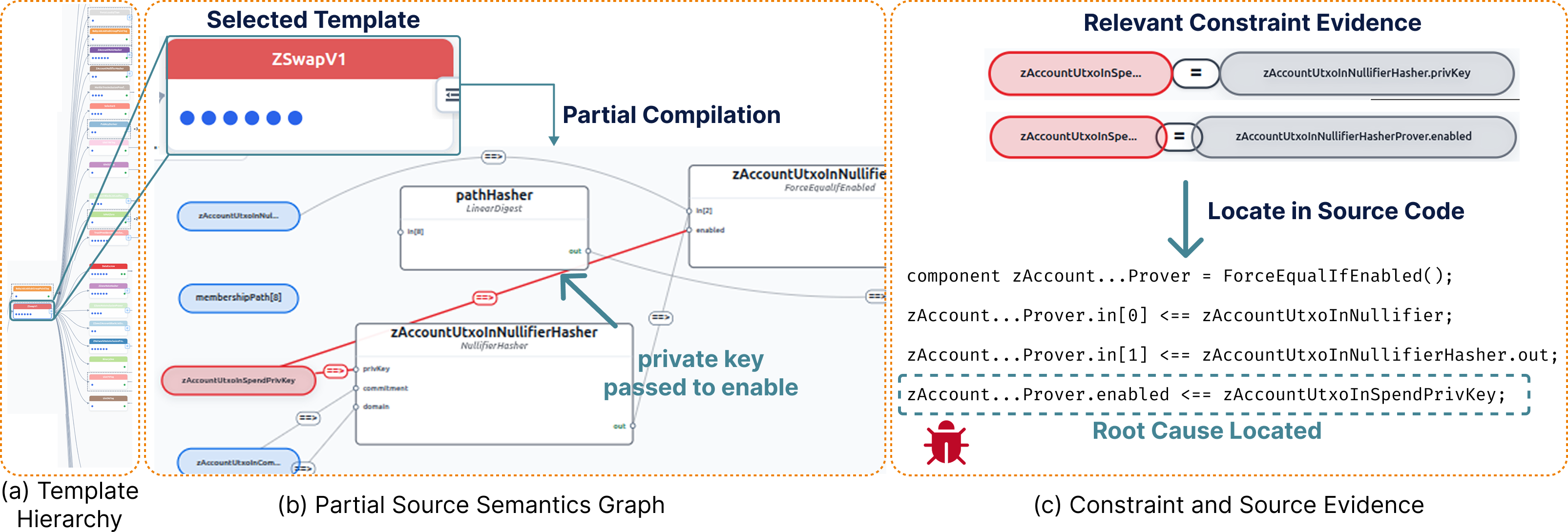}
    \caption{Disabled nullifier verification in Panther's \texttt{ZSwapV1}.
    (a) Select \texttt{ZSwapV1} from the project hierarchy.
    (b) The partial Source Semantics Graph exposes an unsafe dependency from the prover-controlled spend private key to \texttt{ForceEqualIfEnabled.enabled}.
    (c) Constraints and source provenance identify the assignment allowing a zero spend key to disable the nullifier equality check.}
    \label{fig:case2-panther}
\end{figure*}

As shown in \figref{fig:case2-panther}, the project contains many nested components. Selecting \texttt{ZSwapV1} and applying partial compilation exposes its local logic and component connections. The Source Semantics Graph then reveals that the same private-key signal is connected both to the nullifier computation and to the \texttt{enabled} port of the equality checker. The Constraint Enforcement view confirms this dependency, and source provenance identifies the corresponding assignment in source code.

In this case, the equality check is controlled by the prover-supplied spend key. Setting this key to zero disables \texttt{ForceEqualIfEnabled}, allowing the intended nullifier equality check to be bypassed. Recognizing this vulnerability requires understanding both who controls the key and how the checker uses its \texttt{enabled} input. By showing the key's connections to the nullifier computation and the checker together, \textit{CircomVis} helps the analyst identify this unsafe dependency and trace it to the source assignment.

\subsubsection{Case Study Takeaways}

\emph{First}, even a reviewed component can be misused. Zkopru supplies a constant zero to the verifier's \texttt{enabled} port, while Panther supplies a prover-controlled key to the checker's \texttt{enabled} port. This motivates bottom-up review, checking children first and then examining how parents supply their inputs and activate their checks. \emph{Second}, the views reveal different aspects of one local implementation. Zkopru's disabled check is explicit in the constraint equation, whereas the Source Semantics Graph for Panther makes the key's connection to the equality checker easier to follow. Linked views let analysts choose the representation that best exposes the relationship under review.

\begin{table}[t]
  \centering
  \caption{Tested scale and performance for the case-study templates.}
  \label{tab:tested-scale-performance}
  \footnotesize
  \setlength{\tabcolsep}{3pt}
  \begin{tabular*}{\columnwidth}{@{\extracolsep{\fill}}lrrrr@{}}
    \toprule
    \textbf{Template} & \multicolumn{2}{c}{\textbf{Constraints}} & \multicolumn{2}{c}{\textbf{Compile time (s)}} \\
    \cmidrule(lr){2-3}\cmidrule(lr){4-5}
    & Regular & Abstracted & Regular & Abstracted \\
    \midrule
    \shortstack[l]{\texttt{OwnershipProof}} & 21,971 & 7 & 0.354 & 0.061 \\
    \midrule[0.3pt]
    \shortstack[l]{\texttt{ZSwapV1}} & 800,686 & 464 & 4.913 & 0.553 \\
    \bottomrule
  \end{tabular*}
\end{table}

Table~\ref{tab:tested-scale-performance} shows that abstraction reduces constraint counts by more than 99\% in both tested configurations while retaining the parent-side connections needed to inspect the disabled checks. Both modes use \verb|--O0| to disable constraint simplification and keep signal equalities explicit for inspection. Reported times cover compiler execution and artifact output. Full-project compilation still runs separately in the background, so these measurements do not establish total computational savings. Supplementary Section~E provides the configurations and timing procedure.

\subsection{Expert Study}
\label{sec:expert-study}

We conducted a study with six participants experienced in ZK development or auditing. These participants took part in the expert study rather than in the case studies. We examined their diagnosis performance and how they incorporated \textit{CircomVis} into their debugging workflows. We also investigated which representations supported their reasoning.

\subsubsection{Participants and Study Design}
\label{sec:expert-study-design}

Table~\ref{tab:expert-participants} summarizes the participants' backgrounds. We used hands-on experience in production-level ZK circuit development or auditing as the qualification criterion, and all six participants met it. Their Circom experience ranged from two months to five years; familiarity was self-rated on a seven-point scale (1 = not familiar, 7 = very familiar).

\begin{table}[t]
  \centering
  \caption{Participant backgrounds.}
  \label{tab:expert-participants}
  \footnotesize
  \setlength{\tabcolsep}{2pt}
  \renewcommand{\arraystretch}{1.08}
  \begin{tabularx}{\columnwidth}{@{}l c c c c >{\raggedright\arraybackslash}X@{}}
    \toprule
    \textbf{ID} & \shortstack{\textbf{Circom}\\\textbf{experience}} & \shortstack{\textbf{Circom}\\\textbf{familiarity}} & \shortstack{\textbf{Circuit}\\\textbf{development}} & \shortstack{\textbf{Circuit}\\\textbf{auditing}} & \shortstack[l]{\textbf{Relevant}\\\textbf{background}} \\
    \midrule
    \textbf{E1} & 3 years & 7 & Yes & Yes & ZK circuit auditor with 7 years of ZK experience \\
    \midrule[0.3pt]
    \textbf{E2} & 3 years & 6 & Yes & Yes & ZKVM developer \\
    \midrule[0.3pt]
    \textbf{E3} & 2 months & 5 & Yes & No & Theoretical ZK researcher \\
    \midrule[0.3pt]
    \textbf{E4} & 6 months & 6 & Yes & No & \textit{ZKScan} developer with design background \\
    \midrule[0.3pt]
    \textbf{E5} & 1 year & 6 & No & Yes & AIR developer and ZK researcher \\
    \midrule[0.3pt]
    \textbf{E6} & 5 years & 7 & Yes & Yes & Experienced developer of \textit{Plonky3} \\
    \bottomrule
  \end{tabularx}
\end{table}

We defined one task for each of four bug families (Table~\ref{tab:visual-bug-taxonomy}), selecting two primary zkBugs cases and one backup per family for participants familiar with the primary bugs~\cite{zksecurity_zkbugs}. All twelve examples retained the original defect and code needed to reproduce it, with unrelated variables and logic removed to keep scope small and comparable. Both conditions provided VS Code and identical project background, intended function, signal semantics, required security and functional properties, compilation artifacts, and \texttt{inspect} and \texttt{circomspect} results. Adding \textit{CircomVis} to this routine source-based workflow assessed the incremental value of visual support.

Each participant completed four cases in a within-participant design, with one case per task and two per condition. Each case allowed up to 15 minutes to assess whether source code and constraints satisfied the stated properties and explain any inconsistency's location and root cause. The 24 attempts comprised three per task per condition; each primary case appeared three times overall. Case frequencies differed across conditions, as shown in \figref{fig:expert-study-results}(a). We report condition-level outcomes and per-participant scores. Supplementary Section~B provides the protocol.

\subsubsection{Measures and Analysis}
\label{sec:expert-study-measures}

Diagnosis was scored as \verb|0| (target defect not located), \verb|1| (relevant location but incomplete or inaccurate diagnosis), or \verb|2| (correct localization and explanation). Scores 1 and 2 count as localized; 2 counts as complete. Task-level confidence and single-item mental demand were rated on seven-point scales. Participants then completed the System Usability Scale (SUS)~\cite{brooke1996sus} and seven study-specific items on seven-point scales. Although LLM assistance was permitted, no participant used it during formal tasks. We therefore excluded the Issue Cards item and report the remaining six. The supplementary material provides the questionnaire and item-level results.

\begin{figure*}[t]
  \centering
  \includegraphics[width=\textwidth]{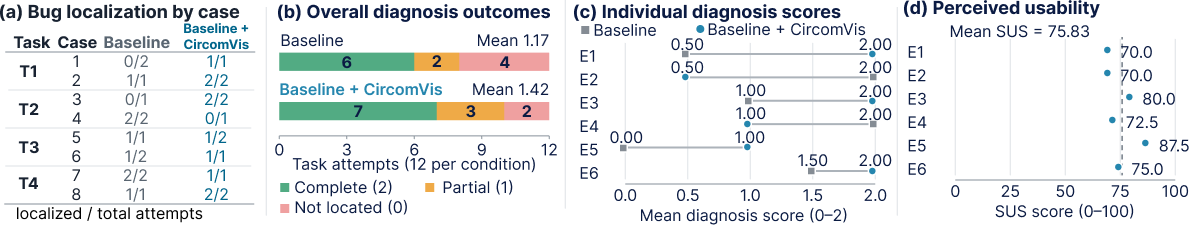}
    \caption{Expert study results.
    (a) Localized/total attempts by case, counting Partial (1) and Complete (2) as localized.
    (b) Diagnosis outcomes for 12 attempts per condition; segments show counts and labels give mean scores.
    (c) Participant mean diagnosis scores over two tasks per condition (gray squares: baseline tools; blue circles: baseline plus \textit{CircomVis}).
    Connected observations involve different assigned cases.
    (d) Individual SUS scores; dashed line: mean 75.83.}
  \label{fig:expert-study-results}
\end{figure*}

Across 12 attempts per condition, baseline tools plus \textit{CircomVis} produced 10 localized and seven complete diagnoses, compared with eight and six for baseline alone (\figref{fig:expert-study-results}b). Mean diagnosis scores were 1.42 and 1.17, respectively; four participants had higher means with \textit{CircomVis} and two with baseline (\figref{fig:expert-study-results}c). With six participants and unequal case frequencies across conditions, these comparisons provide preliminary, descriptive evidence; differences may reflect both tool support and case difficulty.  

Mean SUS was 75.83 (\figref{fig:expert-study-results}d). Median ratings were 6.5/7 for provenance and diagnostic confidence, 6/7 for view coordination and partial debugging, 5/7 for the Template Tree and 4/7 for File Structure.

\subsubsection{Interview Findings}
\label{sec:expert-study-feedback}

We conducted an approximately 30-minute interview with each expert. The findings below summarize participants' retrospective accounts of their debugging strategies and experiences with the system.

\textbf{Participants described the Template Tree view as useful for understanding circuit structure.} E1 explained that \textit{reading circuit code involved mentally constructing a tree and repeatedly recovering earlier context}. E2 similarly described revisiting code to rebuild an overview. E4 emphasized the need to remember relevant context while inspecting a suspected defect. During baseline tasks, E6 recorded template relationships, array assignments, and unresolved questions, but rarely made such notes with \textit{CircomVis}. Together, these accounts suggest that the hierarchy view supported information that participants otherwise maintained mentally or in notes.

All experts were accustomed to debugging in VS Code, but in this study \textbf{they combined source reading with local visual inspection.} E1 and E2 used VS Code alongside the system. E1 first read the code to establish an overview and then used the visualization to inspect local details. E4 also described checking source code and the system together. E5 found that partial debugging made it easier to focus on selected code without repeatedly scrolling through the source. This feedback supports flexible movement between global structure and local inspection.

\textbf{The usefulness of the two graph views depended on the diagnostic question and the participant's preferred representation.} E2 compared the Source Semantics Graph and Constraint Enforcement view to examine the roles of inputs and their relationship to the stated intent. E3 described tracing signals to their templates and checking whether connections and constraints were present. These accounts suggest that linked representations supported targeted diagnostic questions. E1 and E6 used source code for higher-level reasoning and turned to R1CS inspection as an additional check when constraint behavior required closer examination.

\textbf{Experts asked for finer control over density, layout, and expression display.} E2 and E4 found that the constraint view could carry more information than a single question needed. E2 suggested filtering constraints by a selected input to focus the inspection. E6 requested more flexible node positioning and noted that some source expressions read more clearly in code than in the graph. These requests point to dependency-based filtering, adjustable graph layouts, and clearer representations of source expressions.

\subsection{LLM-Assisted Bug Localization}
\label{sec:llm-evaluation}

We compare \texttt{Direct} and \texttt{System} prompts on 40 real-world zkBugs cases, each with intent derived from its documentation. \texttt{Direct} supplies original template source, intent, and candidate source locations; \texttt{System} supplies the same intent with \textit{CircomVis}'s projected partial-debugging context, which includes mocked source, local R1CS evidence, and component-boundary assumptions.

We evaluate three models over ten paired repetitions of the same cases, scoring only LLM suggestions before combination with deterministic analysis. \texttt{Hit@1} tests whether the first returned location matches an annotated root-cause location; \texttt{Coverage@3} tests whether any of the first three matches an annotated diagnostic location. The two sets differ because diagnostic evidence need not identify the root cause. We report mean $\pm$ sample SD across runs on the same 40 cases. We use two-sided exact paired permutation tests with Holm correction.

\begin{table}[t]
\centering
\footnotesize
\setlength{\tabcolsep}{2pt}
\caption{LLM bug-localization performance (\%). Bold indicates the higher mean.}
\label{tab:llm-benchmark}
\begin{tabular}{@{}lcccc@{}}
\toprule
& \multicolumn{2}{c}{Direct} & \multicolumn{2}{c}{System} \\
\cmidrule(lr){2-3}
\cmidrule(lr){4-5}
Model & Hit@1 & Coverage@3 & Hit@1 & Coverage@3 \\
\midrule
Claude-Sonnet-4.6 & $21.0\pm4.3$ & $65.3\pm4.9$ & $\mathbf{38.0\pm3.5}$ & $\mathbf{75.3\pm4.6}$ \\
DeepSeek-v4-Flash & $23.3\pm6.0$ & $65.0\pm3.7$ & $\mathbf{28.0\pm5.4}$ & $\mathbf{71.3\pm5.9}$ \\
GPT-5.6-terra     & $22.8\pm4.0$ & $\mathbf{58.0\pm7.3}$ & $\mathbf{24.8\pm6.3}$ & $46.8\pm5.8$ \\
\bottomrule
\end{tabular}
\end{table}

Table~\ref{tab:llm-benchmark} shows that \textit{CircomVis} context yielded higher mean \texttt{Hit@1} for all three models. Its effect on \texttt{Coverage@3} was model-dependent, improving for Claude-Sonnet-4.6 and DeepSeek-v4-Flash but declining for GPT-5.6-terra. Only Claude's gains and GPT's drop in \texttt{Coverage@3} were significant after Holm correction (Supplementary Section~C.5). This benchmark evaluates localization on documented bugs with supplied intent. It does not measure false alarms on bug-free circuits or human debugging benefits from Issue Cards, and the \texttt{System} context does not isolate individual components' contributions.

\subsection{Lessons Learned}
\label{sec:evaluation-takeaways}

\emph{First}, reviewers should check a child's input assumptions at each use site. Both cases show that the checker was implemented as intended, and that the defect was the enabling value supplied at the use site. Reviewers should trace who controls that value and under what conditions the check can be disabled. A child template guarantees its contract only under the assumptions its parent satisfies, which makes those assumptions part of the review. Experts described mentally reconstructing template relationships, and E3 traced signals back to the templates that consume them. For the same reason, the interface-preserving mock keeps the parent's supplied values visible, because that is where both defects occurred.

\emph{Second}, abstraction should be sized to the diagnostic question. Partial compilation reduces the inspected Zkopru artifact from 21,971 constraints to seven while keeping the parent's own signals and their input origins visible, and that visibility is what makes the smaller artifact useful. Experts set their scope as the question changed, reading the hierarchy for structure, a single template for detail, and constraints as an additional check. When a view carried more constraints than the question needed, they asked to filter it by the selected input. Abstraction should therefore be selectable and tied to what the analyst is asking.

\section{Discussion}
\label{sec:7}

We discuss how \textit{CircomVis} fits existing debugging practices, the role of LLMs, and requirements for extending the approach beyond Circom.

\subsection{Current Practices in Circuit Debugging}
\label{sec:discussion-existing-tools}

A \emph{Confirmed} label reflects a review judgment, but the system neither stores the reviewed parameters nor warns about parameter differences across instances. Users must reassess shared labels when parameters or input assumptions differ. For example, a parent may check the range of only one of a comparator's two inputs (Supplementary Section A.5). Both case studies expose defects in how parents use reviewed children. Checking these conditions remains difficult in source-based workflows. Our formative discussions and expert interviews indicate that source reading remains central. Expert-study participants used VS Code alongside compilation artifacts and static analysis. Compiler \texttt{inspect} and Circomspect identify suspicious patterns, including missing constraints and unsafe component uses~\cite{circom_inspect,circomspect,circomspect_passes}, while ZKAP uses circuit dependence analysis to detect vulnerabilities~\cite{wen2024practical}. These analyses do not generally recover unstated application intent, so even a well-constrained relation may implement the wrong computation.

Testing exercises selected inputs and can miss unintended accepted results. Formal verification proves specified requirements under stated assumptions~\cite{coglio2023formal}; Picus and ConsCS use solver-based reasoning and domain-specific inference to investigate underconstraint~\cite{pailoor2023automated,jiang2025conscs}. Such checks depend on the requirements supplied. AI-assisted auditing helped uncover a critical counterfeiting vulnerability in Zcash's Orchard circuit~\cite{wilcox2026orchard,hopwood2026zip257}, and tools such as zkao target cryptographic code~\cite{zksecurity_zkao}.

\textit{CircomVis} supports intent-guided inspection when developers can state expected behavior and select an appropriate scope. Questions involving relations omitted inside mocked children require revisiting those children under relevant parameters and usage assumptions. Our evaluations cover selected documented vulnerabilities and illustrative defects; broader discovery effectiveness requires further evaluation.

\subsection{The Role of LLMs in Circom Debugging}
\label{sec:discussion-llm}

Participants expected automated suggestions to undergo human review before acceptance. This motivates linking LLM-generated issue cards to source computations and constraint evidence, so users can inspect the basis of each suggestion. Our benchmark evaluates candidate localization; no expert-study participant used LLM assistance during formal tasks, leaving the cards' effects on diagnosis and judgment untested. Future studies could measure false alarms on validated negative cases, isolate context-component effects, and compare debugging with and without issue cards.

LLMs could suggest semantic annotations for signals, whose field values may represent Booleans, bounded integers, amounts, or indices~\cite{circom_data_types}. Declarations and tags do not enforce these meanings~\cite{circom_tags}; proposed annotations could make intent explicit for comparison with actual constraints. LLMs could also translate intent into formal specifications and support Lean~4 proofs~\cite{avigad_lean4_introduction} or solver-based checks. Results validated by a proof checker or solver could strengthen template confirmation, provided child assumptions are explicit and the formal model reliably corresponds to the compiled circuit.

\subsection{Extending the Approach Beyond Circom}
\label{sec:discussion-other-languages}

Although \textit{CircomVis} is designed for Circom, its core ideas (i.e., hierarchy navigation and partial debugging of individual units) could be adapted to other ZK programming languages and frameworks. Function composition in Noir~\cite{noir_docs} and gnark~\cite{gnark_circuit_api}, and nested expression evaluation in Lurk~\cite{lurk_github}, offer potential structures for such adaptation. Extending partial debugging would require linking each selected unit to its relevant constraints.

Other frameworks require more substantial adaptation. Halo2 represents circuit values in a table-like layout~\cite{halo2_arithmetization}, while STARK (Scalable Transparent Argument of Knowledge) systems built with Plonky3 use tabular execution traces~\cite{plonky3_github}. These representations do not directly fit \textit{CircomVis}'s template-tree views. Supporting them would require new methods to select local debugging scopes and visualize constraints across rows and columns.

\section{Conclusion}
\label{sec:8}

We presented \textit{CircomVis}, a visual analytics system that helps developers examine whether circuit constraints enforce their intended behavior. Aggregation and \emph{abstract partial compilation} reduce large constraint systems to manageable local views, exposing each template's own logic while abstracting the internals of confirmed child components and preserving their interfaces. By linking these local relations with source code and the template hierarchy, \textit{CircomVis} brings scattered evidence together and helps developers build an understanding of the circuit through progressive visual inspection.

Two case studies demonstrated how visual inspection connects unsafe signal relationships to the source assignments responsible for disabled security checks. A comparative study with six ZK practitioners showed that the system supports structural understanding and focused inspection alongside source reading, and that diagnosis scores were higher with \textit{CircomVis} overall. A 40-case LLM benchmark showed that CircomVis context increased \texttt{Hit@1} for all three evaluated models, while effects on \texttt{Coverage@3} varied by model. In both case studies, the defect lay at a component boundary, where a parent decides whether a child's checks are active, and visualization makes exactly those boundaries inspectable.

\acknowledgments{
This work is supported by the National Natural Science Foundation of China (NSFC No. 62472099), 
Fundamental and Interdisciplinary Disciplines Breakthrough Plan of the Ministry of Education of China (No. JYB2025XDXM904),
AI for Science Program, Shanghai Municipal Commission of Economy and Informatization (Grant No.2025-GZL-RGZN-BTBX-02028).

We sincerely thank Yiwen Lu and Shuang Liang for their expert advice on zero-knowledge circuits and for valuable discussions on circuit debugging and visualization. We also thank Junming Ren, Zitong Zeng, Zongkun Jiang and Yufei Zhu for their contributions to earlier stages of this work and for their constructive feedback. Their help greatly improved this paper.
}
\bibliographystyle{./Definitions/abbrv-doi-hyperref}

\bibliography{pvis2027}

\end{document}